\documentclass[reprint,aip,jcp]{revtex4-2}

\usepackage{array}[=2016-10-06]

\usepackage{lmodern}
\usepackage[T1]{fontenc}
\usepackage[utf8]{inputenc}
\usepackage{bm}
\usepackage{dcolumn}
\usepackage{graphicx}
\usepackage{amsfonts,amsmath,amssymb}
\usepackage{color}
\usepackage{multirow}
\usepackage{booktabs}
\usepackage{xcolor}
\usepackage{xurl}

\newcommand{\vA}{\mathrm{V}\,\text{\AA}^{-1}}
\newcommand{\Ang}{\text{\AA}}

\begin{document}

\title{From electrofreezing to quantum destabilization of MB-pol water under electric fields}

\author{Richa Rashmi}
\affiliation{Department of Chemistry, University of California San Diego, 
La Jolla, California 92093, United States}

\author{Gaetano Denaro}
\affiliation{Institute for Chemical-Physical Processes, National Research Council of Italy (CNR-IPCF), 98158 Messina, Italy}

\author{Ethan F. Bull-Vulpe}
\affiliation{Department of Chemistry, University of California San Diego, 
La Jolla, California 92093, United States}

\author{Henry Agnew}
\affiliation{Department of Chemistry, University of California San Diego, 
La Jolla, California 92093, United States}

\author{Francesco Paesani}
\email{fpaesani@ucsd.edu}
\affiliation{Department of Chemistry, University of California San Diego, 
La Jolla, California 92093, United States}
\affiliation{Program in Materials Science and Engineering, University of California San Diego, La Jolla, California 92093, United States}
\affiliation{Halicio\u{g}lu Data Science Institute, University of California San Diego, La Jolla, California 92093, United States}
\affiliation{San Diego Supercomputer Center, University of California San Diego, 
La Jolla, California 92093, United States}

\author{Giuseppe Cassone}
\email{giuseppe.cassone@cnr.it}
\affiliation{Institute for Chemical-Physical Processes, National Research Council of Italy (CNR-IPCF), 98158 Messina, Italy}

\begin{abstract}
\noindent
The response of liquid water to intense electric fields couples molecular polarization, cooperative hydrogen-bond (HB) reorganization, and proton transfer. 
Here, we develop a finite-field implementation of MB-pol to investigate bulk water using classical molecular dynamics (MD) and path-integral molecular dynamics (PIMD), supplemented by ring-polymer molecular dynamics (RPMD) for approximate quantum dynamics. 
A static homogeneous field progressively aligns the molecular dipoles and enhances their magnitudes, promotes tetrahedral and six-membered-ring order, suppresses HB exchange and translational motion, and produces persistent orientational correlations. 
At $0.3~\vA$, no sustained translational diffusion is resolved over the analyzed time interval, and orientational and HB correlations become long-lived. 
Analysis of the oxygen structure factor, local environments, crystalline-cluster connectivity, and HB-ring topology reveals extensive, connected ice-like local order in PIMD simulations at $0.4~\vA$, consistent with partial crystallization, with nearly $90\%$ of molecules in ice-like environments and $\sim93\%$ of HB rings being six-membered.
This state differs from the amorphous ferroelectric glassy water (f-GW) state previously obtained from \emph{ab initio} molecular dynamics simulations at $0.15~\vA$, showing that field-induced arrest can lead to distinct microscopic structures. 
MB-pol simulations including quantum fluctuations lose stability between $0.4$ and $0.5~\vA$, compared with approximately $0.9~\vA$ with classical nuclei. 
Although MB-pol does not describe molecular dissociation, its PIMD trajectories lose stability at field strengths close to the ionization thresholds reported in field-emitter experiments. 
This proximity, together with the observed enhancement of proton-sharing fluctuations, suggests that the loss of stability may signal the approach to a dissociative regime.
\end{abstract}

\maketitle

\section{Introduction}

Strong, static, and homogeneous electric fields can induce diverse phenomena in condensed matter, including transient dielectric heating during polarization \cite{English2015,Elgabarty2019}, cooperative molecular reorientation and restructuring of intermolecular networks \cite{Baer2019,CassoneMartelli2024}, and multifaceted catalytic effects \cite{Aragones,Shaik2016,Song_JACS2023,Huang,Cassone_TopCatal,Cassone_ChemSci,Cassone_scirep2017,CassoneJPCL26}. 
HB systems, particularly liquid water, are especially responsive because fields couple directly to molecular dipoles and polarizabilities while reorganizing the cooperative HB network. 
The response of liquid water includes rapid dipolar alignment, shifts in vibrational bands, changes in HB kinetics on picosecond timescales, and translational arrest under sustained strong fields, with water dissociation and proton transport becoming possible at sufficiently high field strengths. 
These couplings, relevant to water at oil--water \cite{Shi2025Nature}, air--water \cite{Amante2026}, and electrochemical interfaces \cite{Gunasekaran2024}, to phase behavior under nanoconfinement \cite{Fu2011}, and to biological proton transfer \cite{Saura2022}, motivate the long-standing question of when a static field can drive freezing directly from the liquid phase, a phenomenon known as ``electrofreezing''.

Atomistic simulations have consistently shown that static electric fields align water dipoles, strengthen specific HBs, and slow both translational and rotational dynamics. 
Pioneering classical simulations reported field-induced ice-like organization and phase transformations, although the predicted transition fields depended strongly on the water model, thermodynamic conditions, and trajectory length \cite{Svishchev1996,Sutmann1998,Yan2014}. 
Subsequent studies revealed pronounced anisotropies in hydration structure, HB kinetics, viscosity, and diffusion that may remain concealed in rotationally averaged structural descriptors \cite{Baer2019,Shafiei2019}.
Static fields were found to reduce self-diffusion through dipolar locking, whereas oscillating fields can enhance molecular mobility within specific frequency regimes \cite{Boyd2021}. 
Under supercooled conditions, simulations employing the TIP4P/2005 model have shown field-enhanced formation of cubic ice or, depending on the conditions, amorphization \cite{Prasad2023}. 
At elevated pressures and field strengths, classical simulations have also predicted the existence of a polarized, high-density ice phase dubbed ice $\chi$.\cite{Zhu2019} 
Collectively, these studies establish that field-induced ordering is a phenomenon frequently observed in molecular simulations. 
They also show, however, that electrofreezing cannot be associated with a single universal electric field threshold, as its occurrence depends on the water model, initial state, other thermodynamic variables such as pressure, field protocol (including the rate at which the field is increased), and nucleation timescale.

First-principles simulations explicitly account for electronic polarization and covalent bond breaking, although their accuracy depends on the approximations adopted within the chosen electronic-structure method. 
For condensed-phase systems, computational cost generally makes density functional theory (DFT) the most practical choice. 
Long, non-equilibrium \emph{ab initio} molecular dynamics (AIMD) simulations have documented field-induced reductions in diffusivity and changes in HB kinetics \cite{Futera2017}, while AIMD-based vibrational spectroscopy has revealed a red shift of the OH-stretching band together with the emergence of an increasingly ice-like orientational structure \cite{Cassone2019}. 
Configurational-entropy analyses of both AIMD and classical molecular dynamics (MD) trajectories have further shown that external fields reduce the entropy of liquid water and reorganize its local molecular environments \cite{ContiNibali2023}. 
In an AIMD study of electrofreezing at ambient conditions using the BLYP-D3/TZVP level of theory, Cassone and Martelli observed a transition into a ferroelectric amorphous state --- termed ferroelectric glassy water (f-GW) --- after approximately 150--200~ps under fields of $0.10$--$0.15~\vA$ \cite{CassoneMartelli2024}. 
The long induction time observed in that study is particularly important: shorter trajectories may exhibit pronounced dynamical slowing without sampling the completed transformation. 
More recently, finite-field simulations using a MACE potential trained on revPBE0-D3 independently indicated that nuclear quantum effects (NQEs) enhance field-induced polarization and further suppress molecular diffusion~\cite{Stocco2025}.

At high field strengths, reactive simulations also predict field-induced autoprotolysis, although its observed onset depends on the model and sampling protocol. Car-Parrinello MD simulations at the PBE \cite{PBE} level by Saitta and co-workers first identified sustained molecular dissociation and correlated proton transport above approximately $0.35~\vA$ \cite{Saitta2012}. Subsequent comparison between Born-Oppenheimer MD and path-integral AIMD simulations at the BLYP-D3 \cite{BLYP1,BLYP2,Grimme1,Grimme2} DFT level showed that proton delocalization can reduce the dissociation-onset field to approximately one-third of its classical-nuclei value (\emph{i.e.}, from $0.3$ to $0.1~\vA$), while simultaneously enhancing proton conductivity \cite{Cassone2020}. 
More recently, enhanced-sampling AIMD simulations with revPBE-D3 \cite{revPBE,Grimme1,Grimme2} quantified the field dependence of the autoionization free energy and $\mathrm pK_{\mathrm w}$~\cite{Litman2025}. Unbiased trajectories identified spontaneous ionization events at $0.36~\vA$ and above at 330~K. The free-energy analysis showed that, under strong fields, the reaction changes from being entropically hindered to entropy driven~\cite{Litman2025}. These results also highlight a methodological difficulty: density functionals developed within the generalized-gradient approximation (GGA) may overstrengthen HBs and underestimate proton-transfer barriers, whereas neglecting NQEs can partially compensate for the resulting overestimated reactivity. Coupled-cluster benchmarks on water and other HB dimers have indeed shown that several commonly used density functionals overestimate field-induced HB strengthening, particularly in the high-field regime \cite{Torre2024,Amadeo2025}.

Comparison with experiments is therefore essential, but requires considerable care. 
Field-emitter measurements on water and ice films have provided evidence of ionization under interfacial fields of approximately $0.3~\vA$ \cite{Stuve2012}. 
For crystalline ice supported on Pt, Rothfuss, Medvedev, and Stuve reported sharp ionization and desorption onsets at $0.44~\vA$ at 109~K and $0.32~\vA$ at 145~K \cite{Rothfuss2003}. 
Room-temperature experiments on thick water films deposited on Pt and Pd similarly detected the emission of protons and other light ions \cite{Hammadi2012}. 
These measurements, however, do not directly probe a homogeneous bulk-liquid threshold. 
Instead, they reflect a combination of interfacial chemistry, metal work function, low-temperature ice or field-condensed water, spatial field enhancement, ionic solvation, and desorption. 

MB-pol provides a complementary framework for investigating these phenomena\cite{palos2024current,paesani2026potentials}. The model represents the many-body expansion of energy in water through data-driven two- and three-body contributions trained on the corresponding coupled-cluster reference energies, combined with one-body distortion, permanent electrostatics, dispersion, and a physically motivated many-body polarization term.
MB-pol accurately reproduces individual many-body contributions to water interaction energies \cite{babin2014development,Zhu2023} and a broad range of gas- and condensed-phase properties \cite{reddy2016accuracy,palos2024current}, including experimental thermodynamic properties \cite{medders2014development,gartner2022anomalies}, a realistic water phase diagram \cite{Bore2023}, as well as the phase behavior of supercooled water~\cite{sciortino2025constraints}. 
MB‑pol(2023) also reproduces the liquid-to-supercritical crossover of water.\cite{Denaro2026} 
Its data-driven many-body description of molecular interactions provides a complementary approach to DFT treatments of water, while avoiding errors associated with approximate density functionals \cite{cohen2012challenges,Dasgupta2021}.
Nevertheless, MB-pol is a model for neutral water: it is not trained to describe the formation of hydronium and hydroxide ions and does not provide a globally reactive potential energy surface for proton transfer. 
Loss of stable propagation of MB-pol trajectories at high field strengths may therefore indicate the limits of the model’s neutral molecular representation and signal the approach to a reactive regime.

Here we develop a finite-field implementation of MB-pol to characterize liquid water under electric fields with both classical and quantum nuclei.
We focus on three main questions: whether the model reproduces the coupled structural and dynamical signatures of electrofreezing; how NQEs reshape field-induced HB topology, polarization, and dynamics; and how the observed range of stable propagation changes with the treatment of nuclear motion. 
The results reveal a coherent sequence from dipolar alignment to topological ordering and dynamical arrest.
NQEs substantially lower the field strength at which MB-pol trajectories lose stability.
Comparisons with reactive simulations and experiments provide context for the relevant field strengths and help assess the limits of MB-pol’s description of molecular water.

\section{Methods}

The simulated systems contained 256 H$_2$O molecules arranged in a cubic cell of side $19.641~\Ang$ under periodic boundary conditions. 
This corresponds to a mass density of $1.01$~g\,cm$^{-3}$. 
Additional simulations were performed with 512 H$_2$O molecules to assess finite-size effects, as reported in the Supporting Information (SI). 
All simulations were carried out with the MB-pol potential\cite{babin2013development,babin2014development,medders2014development}.

\subsection{Finite-field implementation in MBX}

A static homogeneous electric field was applied along the $z$-axis of the simulation cell. 
Classical MD simulations were performed in the electric field range $E=0.0-0.8~\vA$, in steps of $0.1~\vA$, with additional stability tests near $0.9~\vA$. 
PIMD simulations with 32 beads were performed over the field range $E=0.0-0.4~\vA$, using the same field increment, to investigate how NQEs affect structural and thermodynamic properties. 
Additional tests were conducted between 0.4 and $0.5~\vA$. 
Ring-polymer molecular dynamics (RPMD) simulations with 32 beads were performed over the field range $E=0.0-0.4~\vA$ to investigate how NQEs affect dynamical properties. 
The finite-field coupling and the self-consistent polarization response were implemented in the MBX software~\cite{MBX,gupta2025mbx,iyer2026memory}, which uses a modified\cite{babin2013development} Thole-type model\cite{thole1981molecular, burnham2008vibrational} (TTM) to calculate permanent and induced electrostatic interactions under the applied field as:
\begin{equation}
\label{eq:V_elec}
    V_{\mathrm{elec}} = 
    V_{\mathrm{qq}} + 
    V_{\mathrm{q\mu}} + 
    V_{\mathrm{\mu\mu}} +
    V_{\mathrm{pol}} +
    V_{\mathrm{Eq}} +
    V_{\mathrm{E\mu}}
\end{equation}
where the terms correspond to the charge-charge, charge-dipole, dipole-dipole, self-polarization, field-charge, and field-dipole energies, respectively. 
The induced dipoles are converged self-consistently using the conjugate-gradient method in the combined fields of the other induced dipoles, the permanent charges, and the applied field.
At short range, charge-charge, charge-dipole, and dipole-dipole interactions are damped by the TTM4 smearing functions to limit the short-range electrostatic response\cite{burnham2008vibrational}. 
Validation of the external electric field implementation in MBX is discussed in detail in Section S11 of the SI.

\subsection{Classical, path-integral, and ring-polymer simulations}

Classical MD trajectories were propagated in LAMMPS~\cite{LAMMPS} interfaced with MBX~\cite{MBX,gupta2025mbx,iyer2026memory} v1.4.9. 
At each field strength, the trajectory extended over 600~ps with a time step of 0.5~fs.
Configurations were saved every 5~fs, and the final 50~ps of each trajectory were used for analysis.
Simulations were performed in the canonical NVT (constant number of particles, volume, and temperature) ensemble at a target temperature of $300$~K by coupling the systems with a Nos{\'e}-Hoover thermostat set with a relaxation time of 0.5~ps. 
HBs were identified using the geometric criteria $r_{\mathrm{O_{d}O_{a}}}\leq3.5$~\AA{} and $\angle\mathrm{O_{d}{-}H\cdots O_{a}}\geq140^\circ$, where $r_{\mathrm{O_{d}O_{a}}}$ is the distance between the donor and acceptor oxygen atoms and $\angle\mathrm{O_{d}{-}H\cdots O_{a}}$ is the angle formed by the vectors pointing from the hydrogen atom to the donor and acceptor oxygen atoms. 
The interested reader may refer to the SI for the definition of the quantities used to characterize the structural and dynamical response of water. 

Quantum equilibrium sampling was performed using 32-bead PIMD in MBX\cite{MBX,gupta2025mbx,iyer2026memory} interfaced with i-PI \cite{i-pi}. 
The ring-polymer normal modes were thermostatted using the local path-integral Langevin equation (PILE\_L), with a centroid relaxation time of 100~fs. 
PILE\_L uses white-noise Langevin thermostats to sample the canonical ensemble without fitted colored-noise parameters~\cite{Ceriotti2010}.
At each electric field strength, the PIMD trajectory was propagated with a time step of 0.15~fs.
The trajectories ranged in length from approximately 550 to 900 ps (see Figure~S13 of the SI). 
All PIMD trajectories were initialized from the same molecular configuration to control for differences in starting structure across field strengths. 
Structural quantities from PIMD were calculated using bead-resolved configurations. 
Dynamical properties and instability thresholds were obtained from 32-bead RPMD simulations using MBX/i-PI \cite{MBX,i-pi}. 
Each RPMD trajectory was initialized from a configuration equilibrated by PIMD at the corresponding field strength and propagated for at least 200~ps with a time step of 0.15~fs. 
The final 50~ps of each trajectory were used for analysis.

\section{Results and Discussion}

\subsection{Structural and dipolar response}

Increasing the electric field initially aligns the molecular dipoles and promotes tetrahedral and six-membered-ring order in the HB network.
These changes are accompanied by slower HB-partner exchange and translational motion, with dynamical arrest observed near $0.3~\vA$.
In PIMD simulations, structural order continues to increase up to $0.4~\vA$.
With classical nuclei, tetrahedral and ring order decrease above approximately $0.3~\vA$ before increasing again at higher fields.

\begin{figure}[t!]
    \centering
    \includegraphics[width=\linewidth]{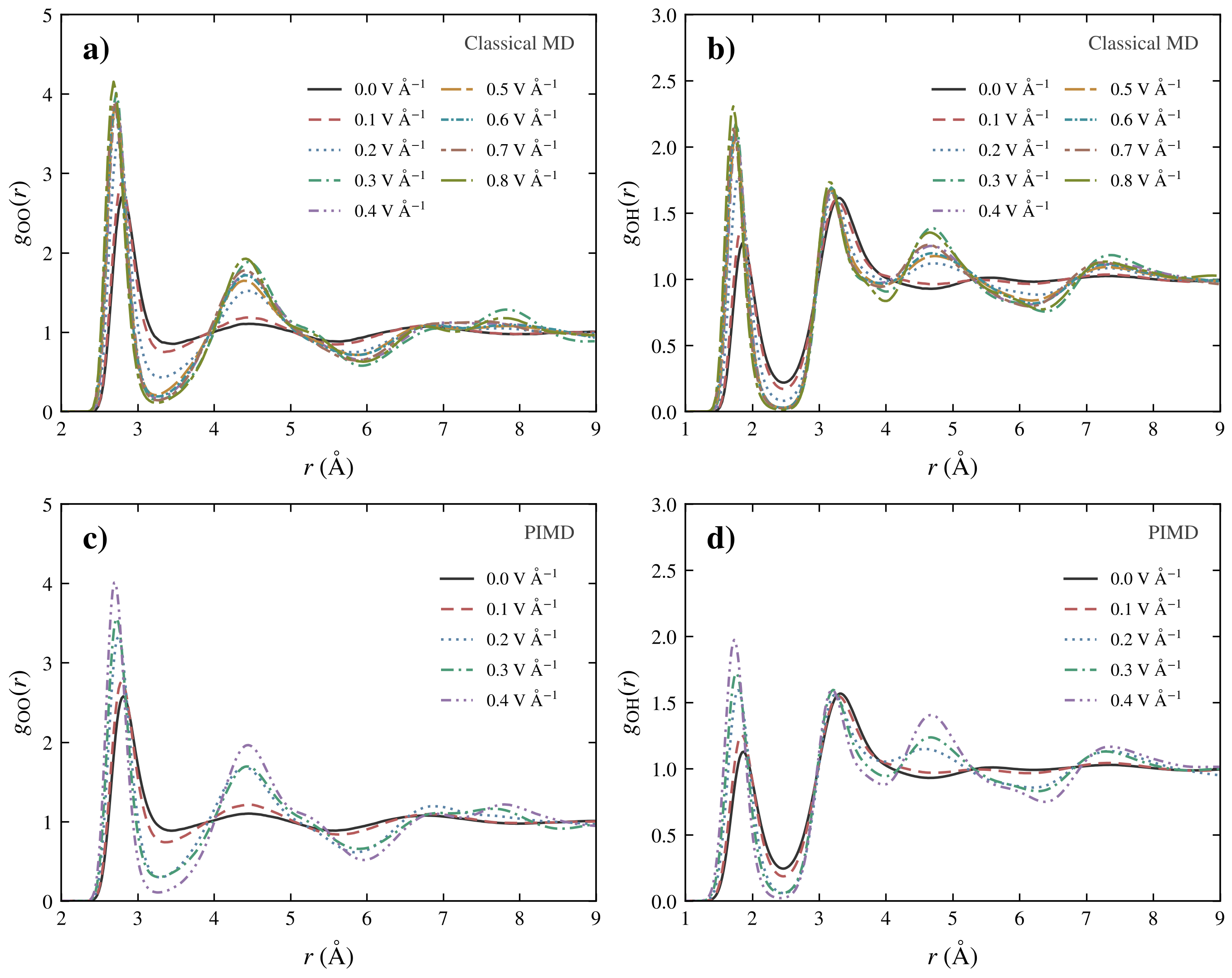}
    \caption{\small Oxygen-oxygen (a,c) and oxygen-hydrogen (b,d) radial distribution functions from classical-nuclei MD (top) and quantum-nuclei PIMD (bottom) simulations at different electric field strengths (see legends).}
    \label{fig:rdf}
\end{figure}

The earliest signature of electric-field-induced structuring is the progressive sharpening of the classical (Fig.~\ref{fig:rdf}a) and quantum (Fig.~\ref{fig:rdf}c) radial distribution functions (RDFs). 
As the field increases, the first peak near $2.8~\Ang$ in the oxygen-oxygen RDF ($g_{\mathrm{OO}}$) increases in height, the minimum between the first and second shells deepens, and the second-shell feature near $4.5~\Ang$ becomes increasingly distinct. 
The corresponding oxygen-hydrogen RDF ($g_{\mathrm{OH}}$) develops more clearly separated intermolecular features, with field-dependent changes in peak positions in both classical MD (Fig.~\ref{fig:rdf}b) and PIMD (Fig.~\ref{fig:rdf}d) simulations. 
MB-pol thus reproduces the qualitative trends in field-induced ordering previously observed in simulations with classical nuclei using empirical force fields or DFT \cite{Sutmann1998,Futera2017,Shafiei2019,Cassone2019,CassoneMartelli2024}.
The relevant field strengths, however, differ substantially among models and simulation protocols, with early MD simulations reporting similar effects at fields as high as $3~\vA$ \cite{Sutmann1998}.
On the other hand, the qualitative agreement between simulations using rigid\cite{Sutmann1998,Shafiei2019} and flexible \cite{Svishchev1996} empirical force fields or DFT \cite{Futera2017,Cassone2019,CassoneMartelli2024} and the present MB-pol simulations is important because it shows that field-induced ordering also emerges in a flexible, many-body potential trained on coupled-cluster reference data. 
At the same time, the comparison should not be reduced to peak heights alone: earlier simulations demonstrated that the field partitions the hydration shells into strongly anisotropic subenvironments even when spherically averaged RDFs change only modestly \cite{Baer2019,Shafiei2019}. 
The present RDFs therefore provide a conservative, rotationally averaged measure of an ordering process that is intrinsically directional. 
The increase in peak heights is qualitatively similar to that reported recently from long AIMD simulations \cite{CassoneMartelli2024}, while the larger MB-pol simulation cell permits analysis over longer distances. 

The HB network reorganizes in concert with the radial structure. The average number of HBs increases from approximately $3.2-3.4$ per molecule (depending on nuclear quantization) at zero field to nearly four at $E\gtrsim0.3~\vA$ (Fig.~S1 and Table S1 of the SI), while the fourfold-coordinated two-donor/two-acceptor ($2\mathrm D2\mathrm A$) environment is dominant in the same field regime (Fig.~S2 of the SI). 
Concomitantly, six-membered HB rings are selected from the broader zero-field ring distribution (Fig.~S3 of the SI). The concurrent increases in HB coordination, ring regularity, and shell separation are consistent with the formation of tetrahedral networks reported in the earliest electrofreezing simulations \cite{Svishchev1996,Sutmann1998} and in later efforts to distinguish genuine field-induced freezing from simple orientational alignment \cite{Yan2014,Prasad2023}.

\begin{figure}[t!]
    \centering
    \includegraphics[width=\linewidth]{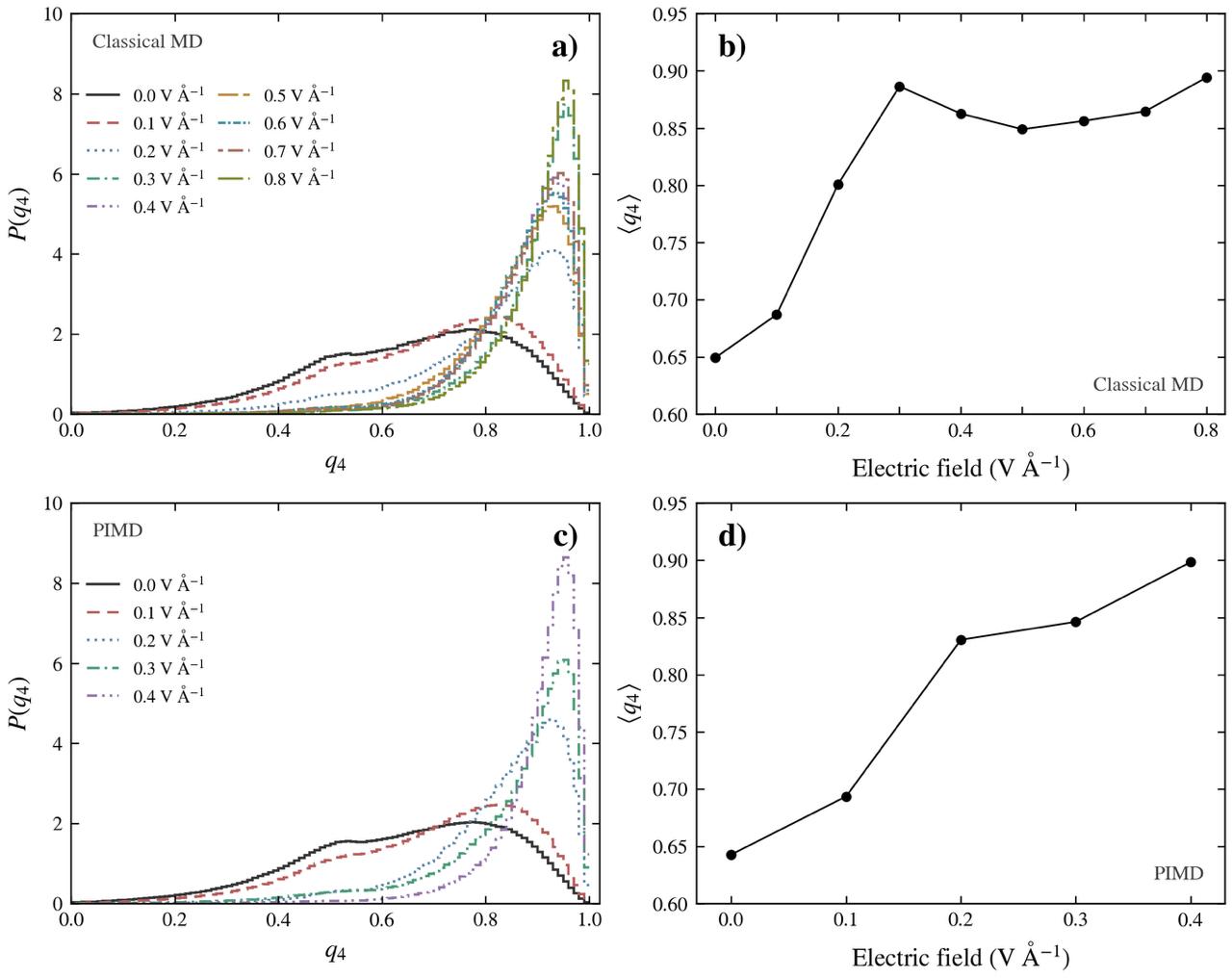}
    \caption{\small Probability distribution (a,c) and average value (b,d) of the orientational tetrahedral order parameter $q_{4}$ from classical-nuclei MD (top) and quantum-nuclei PIMD (bottom) simulations at different electric field strengths.}
    \label{fig:q4}
\end{figure}

The orientational tetrahedral order parameter $q_{4}$ \cite{Errington2001} supplies a particularly sensitive view of this reorganization. 
Its distributions from classical MD and PIMD simulations are shown in Figs.~\ref{fig:q4}a,c, respectively.
The average $q_{4}$ value increases in both classical MD and PIMD simulations from approximately $0.63-0.65$ at zero field to approximately $0.85-0.90$ near 0.3~$\vA$. 
With classical nuclei, $\langle q_{4}\rangle$ decreases slightly above $0.3~\vA$ before increasing again at higher field strengths, while the average molecular dipole magnitude continues to increase (see below).
This nonmonotonic behavior indicates that stronger molecular polarization does not necessarily imply greater local tetrahedral order.

Alignment of the molecular dipoles with the applied field is accompanied by a reorganization of the HB network.
Weak and intermediate fields favor fourfold coordination and six-membered rings.
Once most molecular dipoles are aligned with the field, further polarization may distort the local tetrahedral geometry.
This interpretation is consistent with previous analyses showing that a field can simultaneously strengthen selected HBs and introduce structural anisotropy \cite{Baer2019,Shafiei2019}.

\begin{figure}[t!]
    \centering
    \includegraphics[width=\linewidth]{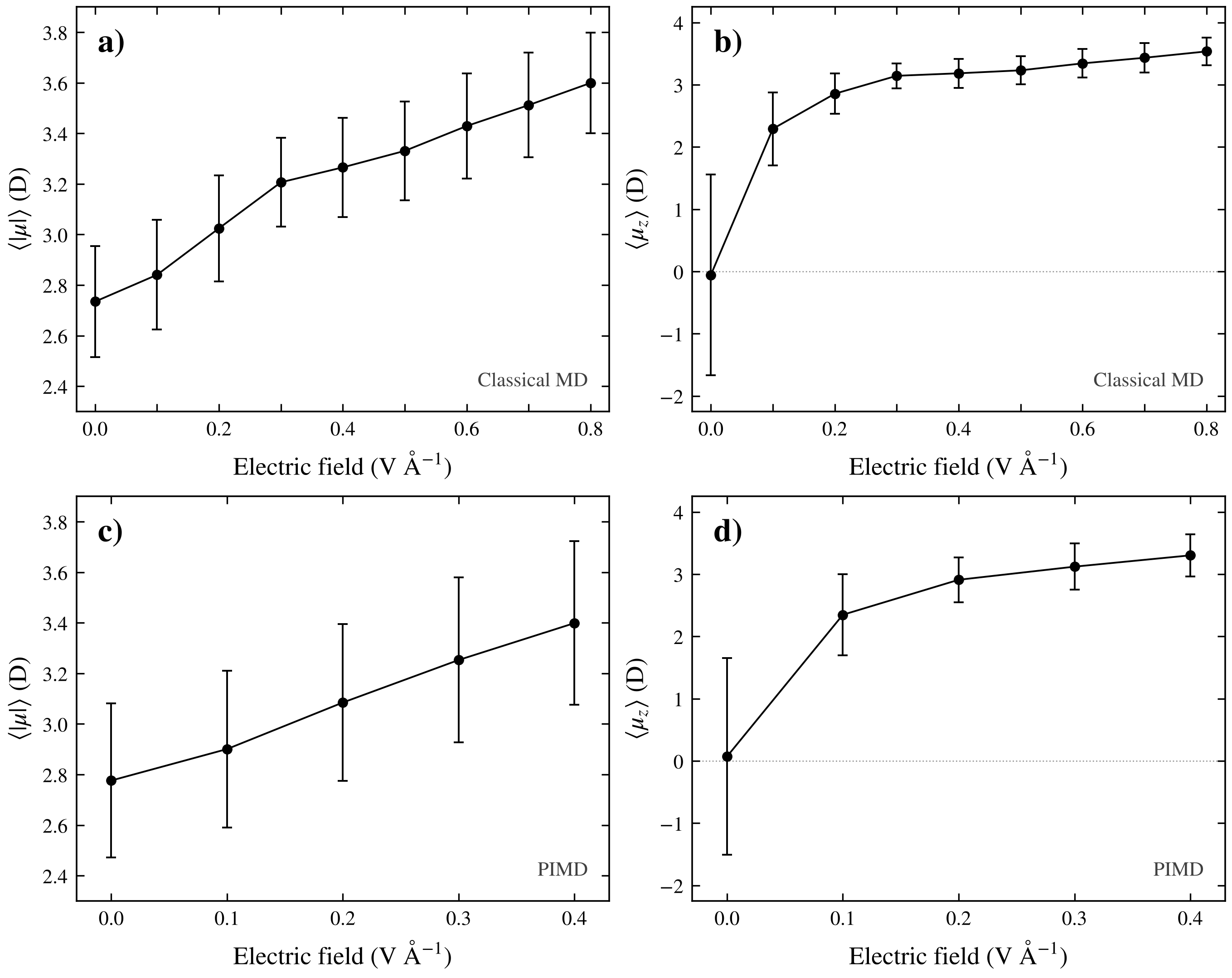}
    \caption{\small Average molecular dipole magnitude (a,c) and average component of the dipole along the electric field direction (b,d) from classical-nuclei MD (top) and quantum-nuclei PIMD (bottom) at different electric field strengths. Error bars represent standard deviations.}
    \label{fig:dipoles}
\end{figure}

The dipolar response clarifies how the field drives the network transformation. 
With classical nuclei, the average dipole magnitude increases continuously from $\sim$2.73~D at zero field to $\sim$3.60~D at $0.8~\vA$ (Fig.~\ref{fig:dipoles}a), while its distribution shifts to larger values (Fig.~S4 of the SI). 
By contrast, the field-parallel component changes much more abruptly: $\langle\mu_z\rangle$ rises from a zero-field value fluctuating around zero to roughly 2.3~D already at $0.1~\vA$ and increases more gradually above approximately $0.3~\vA$, as displayed in Fig.~\ref{fig:dipoles}b. 
These two quantities isolate complementary responses. 
Molecular reorientation toward the electric field direction dominates the initial increase in $\langle\mu_z\rangle$, whereas intramolecular deformation and many-body polarization continue to increase $\langle|\boldsymbol\mu|\rangle$ after most of the orientational response has saturated. 
As shown in Figs.~\ref{fig:dipoles}c,d, a similar trend is observed in the PIMD simulations, with broader distributions (Fig.~S4 of the SI). 
This behavior is consistent with the finding of Shafiei \emph{et al.} that polarizable water models respond more strongly than nonpolarizable ones because the field-enhanced molecular dipole moments stabilize the aligned HB network \cite{Shafiei2019}. 
Furthermore, the slope of the approximately linear increase in the average molecular dipole magnitudes below $0.3~\vA$ (Figs.~\ref{fig:dipoles}a,c) yields an effective liquid-state field-response polarizability of approximately $32$ $a_{0}^{3}$. 
This estimate includes polarization and the accompanying changes in molecular geometry and the HB network. 
Its value is similar to that inferred from BLYP-D3 AIMD simulations \cite{Cassone2019}, which predict larger molecular dipole magnitudes, possibly reflecting delocalization errors. 

\subsection{Dynamical arrest and ice-like order}

\begin{figure}[t!]
    \centering
    \includegraphics[width=\linewidth]{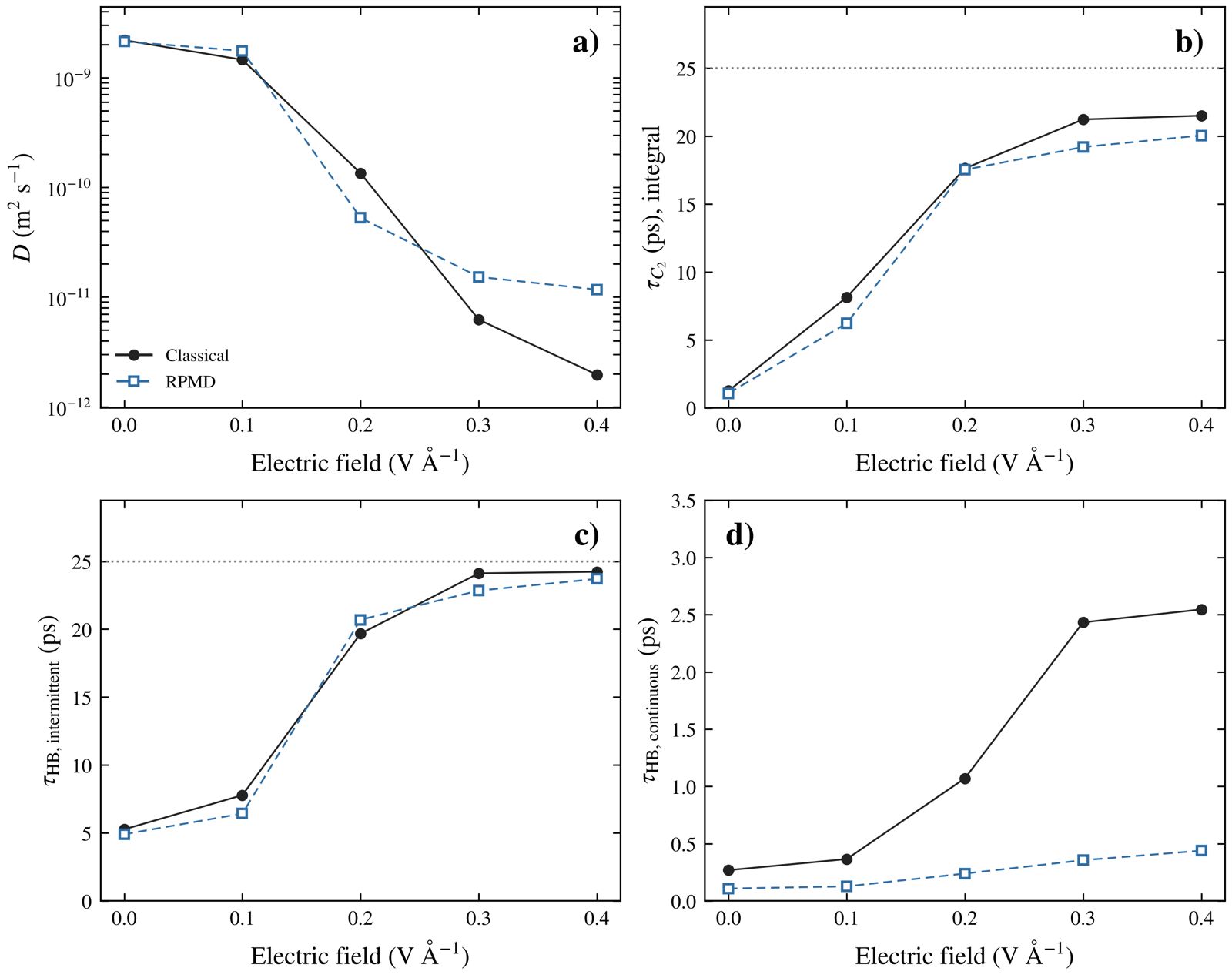}
    \caption{\small Dynamical response of MB-pol water from classical MD (filled black circles) and RPMD (open blue squares): translational (a), rotational (b), and intermittent (c) and continuous (d) HB correlations. (a) Translational self-diffusion coefficient of the oxygen atoms as a function of the applied electric field intensity. 
    (b) Correlation-time estimate of the second-rank dipolar autocorrelation function at different field strengths. 
    (c) Intermittent and (d) continuous HB correlation-time estimates as a function of the external field magnitude. 
    Both rotational (b) and hydrogen-bond (c,d) correlation-time estimates use a maximum lag of 25~ps.}
    \label{fig:dynamics}
\end{figure}

The effects of field-induced polarization are particularly evident in the dynamical properties reported in Fig.~\ref{fig:dynamics}. 
In fact, translational motion of the water molecules is strongly suppressed in the $0.1-0.4~\vA$ field range. 
As shown in Fig.~\ref{fig:dynamics}a, the self-diffusion coefficient decreases from about $2.2\times10^{-9}$~m$^2$\,s$^{-1}$ at zero field to $1.5\times10^{-9}$~m$^2$\,s$^{-1}$ at $0.1~\vA$ and approximately $1.5\times10^{-10}$~m$^2$\,s$^{-1}$ at $0.2~\vA$ with classical nuclei. 
At higher field strengths, no sustained translational diffusion is resolved over the analyzed time interval, consistent with confinement within the nearest-neighbor cage on this timescale. 
NQEs do not lead to a systematic increase in molecular mobility across the field range examined, and the same dynamical crossover from a diffusive to a translationally arrested regime is observed in RPMD simulations (Fig.~\ref{fig:dynamics}a).   

At zero field, the second-rank rotational correlation function $C_2(t)$ decays to nearly zero by 10~ps in both classical MD and RPMD simulations (Fig.~S5 of the SI).
At $0.1~\vA$, the decay becomes less pronounced over the sampled time interval, while a long-time plateau appears at $0.2~\vA$. 
From $0.3~\vA$ onward, $C_2(t)$ exhibits little decay over the observation window in both classical MD and RPMD simulations. 
These observations are consistent with persistent field-induced orientational order, with molecular dipoles preferentially aligned along the field. 
The corresponding correlation-time estimates $\tau_{C_{2}}$ also approach a nearly constant value in the same field range  (Fig.~\ref{fig:dynamics}b).

The HB network also relaxes more slowly in this field range. Near $0.3~\vA$, the intermittent HB correlation-time estimate approaches the upper bound set by the 25 ps integration window in both classical MD and RPMD simulations (Fig.~\ref{fig:dynamics}c). 
On the other hand, the faster decay of the continuous HB correlation function leads to a different response of the associated correlation time depending on the inclusion of NQEs. In fact, the continuous HB correlation time with classical nuclei grows from $\sim$0.25~ps at zero field to $\sim$2.5~ps around $0.3-0.4~\vA$, while the RPMD values increase more gradually within the narrower range $0.1-0.5$~ps, as displayed in Fig.~\ref{fig:dynamics}d. 
Individual HBs therefore persist longer, and those that break transiently have a high probability of reforming with the same partner. 
The similar suppression of diffusion and HB-partner exchange in classical MD and RPMD simulations supports field-induced arrest, although the substantially shorter continuous HB lifetimes in RPMD simulations reveal a stronger quantum effect on uninterrupted HB persistence. 
The shorter continuous HB lifetimes and long-lived intermittent correlations suggest that HBs can break and reform between the same molecular partners without substantial reorganization of the network. 

Static-field-induced reductions of translational and rotational mobility were previously obtained from both classical MD and AIMD simulations \cite{Futera2017,Shafiei2019,Baer2019,Boyd2021,CassoneMartelli2024}. 
The present MB-pol data show the convergence of several complementary indicators near $0.3~\vA$: near-saturation of orientational polarization, dominance of six-membered rings, persistent HB correlations, and strongly suppressed diffusion occur together. Taken together, these structural and dynamical observations provide stronger evidence for electrofreezing-like arrest than changes in the RDFs alone. Quantitatively, arrest is observed near $0.3~\vA$ in all presented MB-pol simulations, compared with the structural transition at $\sim0.10-0.15~\vA$ reported from long BLYP-D3 AIMD trajectories \cite{CassoneMartelli2024}. Direct comparison of the $\sim0.15~\vA$ AIMD data with classical- and quantum-nuclei MB-pol simulations carried out at the stronger field of $0.2~\vA$ reveals that whereas the AIMD trajectory already samples a ferroelectric glassy water (f-GW) structure, MB-pol water retains finite translational mobility, as indicated by the analyses discussed above (Fig. \ref{fig:dynamics}). 

The quantitative differences between AIMD and MB-pol predictions should be considered in light of the sensitivity of field-induced HB strengthening to the electronic-structure approximation. 
CCSD(T) benchmarks show that several density functionals overestimate this strengthening in the water dimer at fields of approximately $1-2~\vA$ \cite{Torre2024}. 
Finite-field simulations using machine-learned models by Stocco \emph{et al.} likewise report suppression of molecular diffusion, with NQEs enhancing both field-induced polarization and diffusional slowing \cite{Stocco2025}. 
In the present MB-pol simulations, classical and quantum nuclei produce the same qualitative sequence of dipolar alignment, HB-network ordering, and suppression of diffusion up to approximately $0.3~\vA$. 
This similarity indicates that nuclear quantization does not qualitatively alter the ordering and slowing observed in this field range, even though it markedly lowers the high-field stability limit discussed in the next section.

\begin{figure*}[t]
    \centering
    \includegraphics[width=\linewidth]{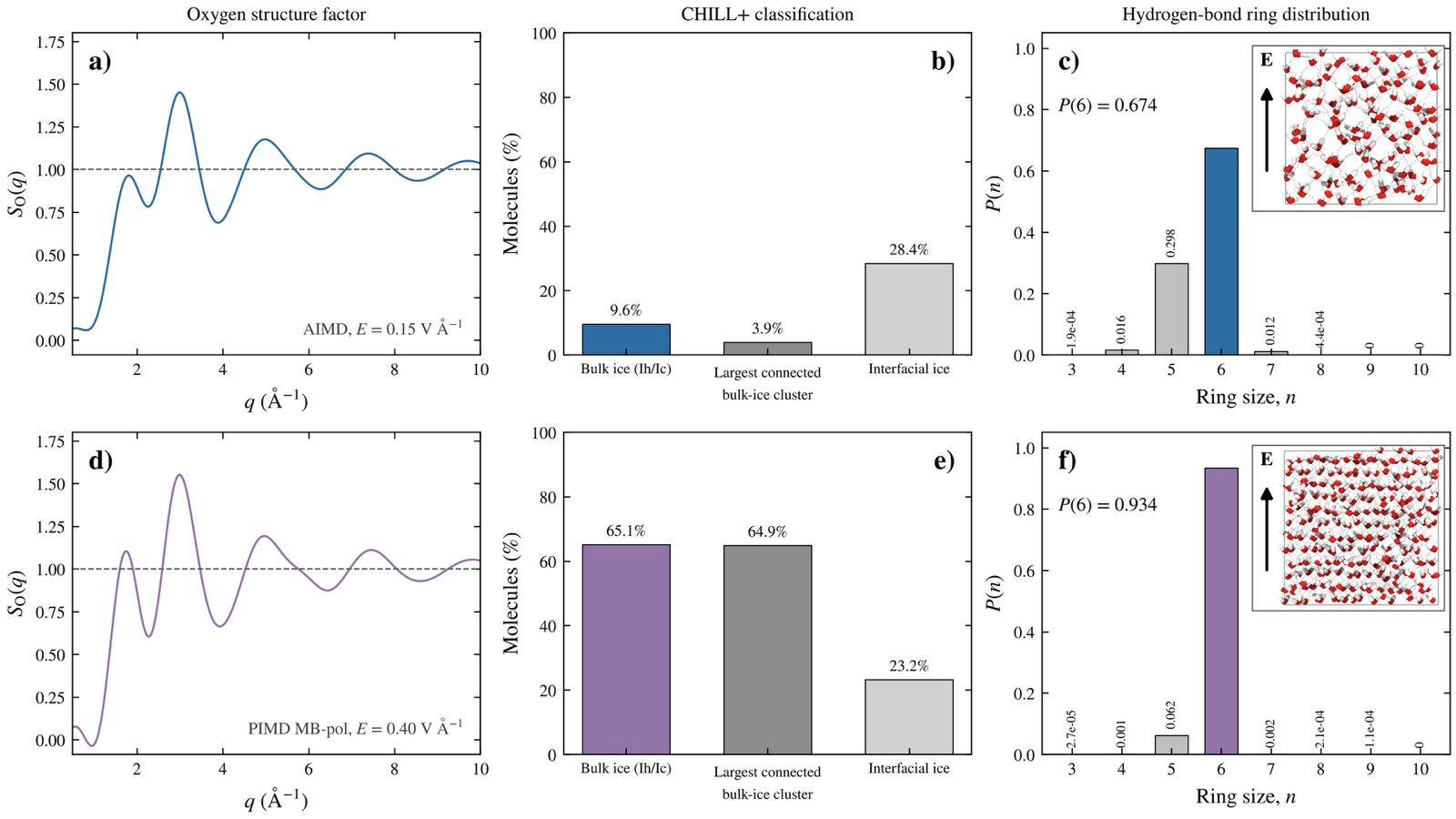}
    \caption{\small The upper row shows results from the AIMD trajectory at $0.15~\vA$ from Ref.~\citenum{CassoneMartelli2024}, whereas the lower row shows the PIMD MB-pol trajectory at $0.4~\vA$. 
    (a,d) Oxygen-oxygen structure factors, $S_{\mathrm O}(q)$, calculated from $g_{\mathrm{OO}}(r)$ using a real-space cutoff of $7.92$ {\AA} and a Lorch window; the dashed line denotes the uncorrelated limit $S_{\mathrm O}(q)=1$. 
    (b,e) Average fractions of molecules in bulk ice-Ih/Ic environments, in the largest connected bulk-ice cluster, and in interfacial ice environments identified by CHILL+~\cite{NguyenMolinero2015}. 
    The reported values are trajectory averages over the last 50 ps of dynamics. 
    (c,f) Normalized distributions, $P(n)$, of shortest-path HB rings containing $n$ water molecules, with the final configuration of each trajectory shown in the inset.}
    \label{fig:crystallinity_comparison}
\end{figure*}
To characterize the structure associated with field-induced arrest, we compare the last 50~ps of the AIMD trajectory of Ref.~\citenum{CassoneMartelli2024} at $0.15~\vA$ with the last 50 ps of the PIMD MB-pol trajectory at $0.4~\vA$ (Fig.~\ref{fig:crystallinity_comparison}).
At the respective field strengths, both systems exhibit pronounced orientational order and dynamical arrest. 
The oxygen structure factors, $S_{\mathrm O}(q)$, shown in Figs.~\ref{fig:crystallinity_comparison}a and \ref{fig:crystallinity_comparison}d, exhibit broadly similar oscillatory profiles, including a principal maximum near $3\,\text{\AA}^{-1}$.
The PIMD curve (Fig.~\ref{fig:crystallinity_comparison}d) displays a modestly more pronounced low-$q$ feature and enhanced higher-order oscillations. 
Nevertheless, neither curve contains sufficiently sharp features to establish crystallinity from $S_{\mathrm O}(q)$ alone. 
This limitation partly reflects the finite simulation cells and the common real-space truncation used in transforming the oxygen-oxygen RDF ($g_{\mathrm{OO}}$). 
The reciprocal-space analysis therefore indicates enhanced intermediate-range oxygen ordering in the MB-pol PIMD simulations, although a more complete structural interpretation requires considering  these results alongside the local-order and HB-topology descriptors.

A much clearer distinction emerges from the classification based on the CHILL+ local-structure algorithm \cite{NguyenMolinero2015} reported in Figs.~\ref{fig:crystallinity_comparison}b and \ref{fig:crystallinity_comparison}e. 
On average, only $9.6\%$ of the molecules in the AIMD trajectory are classified as having bulk ice-Ih/Ic environments, while the largest connected bulk-ice cluster contains $3.9\%$ of the molecules.
The larger fraction classified as interfacial ice, approximately $28.4\%$, indicates substantial local ice-like organization without a comparably large connected bulk-ice cluster. 
By contrast, in the PIMD MB-pol trajectory the average bulk-ice fraction reaches $65.1\%$, and the largest connected bulk cluster contains $64.9\%$ of all water molecules. 
The near equality of these two quantities shows that nearly all molecules classified as bulk ice belong, on average, to the largest connected cluster. 
Including the additional interfacial-ice population of $23.2\%$, $\sim88.3\%$ of the molecules are classified as ice-like. 
It should be noted that, while the reported connectivity analysis establishes that nearly all bulk ice-like molecules belong to one cluster, it does not establish that all interfacial ice-like molecules join that cluster. 
The large cluster fraction supports extensive ice-like organization over the analyzed sampling interval.

The HB-ring distributions in Figs.~\ref{fig:crystallinity_comparison}c and \ref{fig:crystallinity_comparison}f provide a complementary probe of HB-network topology. 
Six-membered rings are already the most common topology in the AIMD f-GW state, with $P(6)=0.674$ ($67.4\%$), but coexist with a substantial population of five-membered rings, $P(5)=0.298$ ($29.8\%$), and an overall fraction of non-six-membered rings of $32.6\%$. 
This broader distribution is consistent with the topological disorder reported for f-GW \cite{CassoneMartelli2024}. 
In the PIMD MB-pol trajectory at $0.4~\vA$, six-membered rings account for $93.4\%$ of the detected shortest-path rings, five-membered rings account for $6.2\%$, and all other ring sizes together account for only $0.4\%$. 
The predominance of six-membered rings, together with the large connected CHILL+ bulk-ice cluster, supports partial crystallization more strongly than either descriptor alone. 
Notably, similar partial crystallization is also observed with classical nuclei, as displayed in Fig.~S6 and Table~S2 of the SI. 

Taken together, these results distinguish two microscopic structures associated with field-induced arrest. 
The AIMD trajectory at $0.15~\vA$ was found to retain substantial topological disorder and only small connected bulk-ice clusters, consistent with its previous description as ferroelectric glassy water \cite{CassoneMartelli2024}. 
The PIMD MB-pol trajectory at $0.4~\vA$ contains much more extensive connected ice-like order, consistent with partial crystallization. 
The comparison therefore shows that persistent polarization and suppressed diffusion do not uniquely identify the microscopic structure of an arrested state. 
We next examine how the higher-field limits of stable MB-pol propagation relate to reactive simulations and experimental ionization measurements.

\subsection{Relation to reactive simulations and experimental ionization fields}

The MB-pol trajectories lose stable propagation near $0.9~\vA$ with classical nuclei and between 0.4 and $0.5~\vA$ with quantum nuclei, in both PIMD and RPMD. 
Nuclear quantization therefore lowers the observed stability-limit field by approximately a factor of two. 
This limit is distinct from the near-saturation of orientational alignment around $0.3~\vA$. 
Since MB-pol is rigorously constructed from the many-body expansion for neutral water, loss of stable sampling may signal the approach to a regime in which dissociation becomes relevant. 
However, since MB-pol does not describe the hydronium/hydroxide product basin, this stability limit does not by itself determine the physical dissociation threshold.

The classical MB-pol instability lies well above the fields at which reactive AIMD studies report ionization. 
PBE-based Car-Parrinello MD simulations predicted sustained dissociation and correlated proton transport near $0.35~\vA$ \cite{Saitta2012}, while classical-nuclei BLYP-D3 AIMD gave an onset near $0.3~\vA$ \cite{Cassone2020}. 
Likewise, spontaneous ionization was observed at $0.36~\vA$ and above in unbiased revPBE-D3 AIMD trajectories at 330 K, with enhanced sampling used separately to characterize the field-dependent autoionization free energy \cite{Litman2025}. 
These AIMD simulations describe charge separation and ionic stabilization, whereas MB-pol describes the response and stability of neutral molecular water. 
Nevertheless, both approaches reveal broadly consistent trends in field-induced destabilization, including a reduction in the relevant field scales when NQEs are included. 
The AIMD dissociation onsets and MB-pol stability limits probe different aspects of this response, with quantitative values that depend on the underlying potential energy surfaces, temperature, treatment of nuclear motion, and sampling protocol. 
In this context, the comparison in Table~\ref{tab:thresholds} highlights the qualitative consistency among the different approaches and the complementary insight provided by MB-pol into the stability of molecular water under strong electric fields.

%
\begin{table*}[t]
\centering
\caption{\small Electric field ranges for loss of stable propagation and ionization of water.
The reported values concern different observables and are specific to the stated models and conditions.}
\label{tab:thresholds}

\small
\begin{tabular}{l l l p{6.1cm}}
\toprule
Study
& Method
& Field strength ($\vA$)
& Principal observations \\
\midrule

This work, MB-pol
& Classical MD
& $\sim 0.9$
& Loss of stable propagation of neutral molecular trajectories. \\

This work, MB-pol
& PIMD \& RPMD
& $0.4$--$0.5$
& Quantum-lowered limit of stable propagation of neutral molecular trajectories. \\

Saitta \emph{et al.} \cite{Saitta2012}
& Classical Car-Parrinello MD
& $\sim 0.35$
& Sustained dissociations in bulk liquid water. \\

Cassone \cite{Cassone2020}
& Classical AIMD \& PI-AIMD
& $\sim 0.1$--$0.3$
& NQEs lower the AIMD ionization onset and increase proton conductivity. \\

Litman and Michaelides \cite{Litman2025}
& Classical revPBE-D3 AIMD
& $\geq 0.36$
& Spontaneous events at 330~K. \\

Rothfuss \emph{et al.} \cite{Rothfuss2003}
& Experiment
& 0.44 (109~K); 0.32 (145~K)
& Ionization/desorption of ice on a Pt field emitter; interfacial, metal-assisted process. \\

Stuve \cite{Stuve2012}
& Experimental review
& $\sim 0.3$
& Characteristic interfacial water-ionization field. \\

\bottomrule
\end{tabular}
\end{table*}

The reduction in the MB-pol stability-limit field when NQEs are included in PIMD and RPMD simulations follows the same qualitative trend reported in PI-AIMD simulations. 
In particular, NQEs were found to lower the dissociation onset in BLYP-D3 simulations from approximately $0.3~\vA$ to $0.1~\vA$ and enhance proton conductivity in water \cite{Cassone2020}.
A similar quantum enhancement of field-induced dissociation has also been reported for liquid hydrogen fluoride \cite{Amante2025}. 
The influence of the underlying potential energy surface also requires separate consideration. 
Delocalization error in DFT can affect charge redistribution \cite{delocalization_error}, and coupled-cluster benchmarks have identified excessive HB strengthening for several density functionals in the water dimer at fields of approximately $1-2~\vA$ \cite{Torre2024}. 

The proton-sharing coordinate $\delta=r(O{_d}-H)-r(H{\cdots{O_{a}}})$, defined as the difference between the donor--H and acceptor--H distances, measures how strongly a proton is shared within a HB. 
Values near $\delta=0$ identify configurations in which the proton is nearly equidistant from the two water oxygens. 
In MB-pol water, a field of \(0.4\,\mathrm{V\,\mathring{A}^{-1}}\) sharpens the distribution and shifts its peak from approximately \(-0.9\) to \(-0.8\,\mathrm{\mathring{A}}\) in both classical-nuclei and PIMD simulations (Fig.~6a). 
The classical-nuclei distributions decay well before
$\delta=0$, and the broader PIMD distributions extend to positive $\delta$ both in the zero-field regime and, especially, at a field strength of $0.4~\vA$ (Fig.~6b). 
Importantly, the field substantially enhances the PIMD probability density near $\delta=0$ relative to zero field. 
The resulting proton-sharing configurations include ion-pair-like coordination geometries (see inset of Fig.~6 and Fig.~S11 of the SI), consistent with an approach to a reactive regime while stable MB-pol propagation is still possible.
\begin{figure}[t!]
    \centering
    \includegraphics[width=0.95\linewidth]{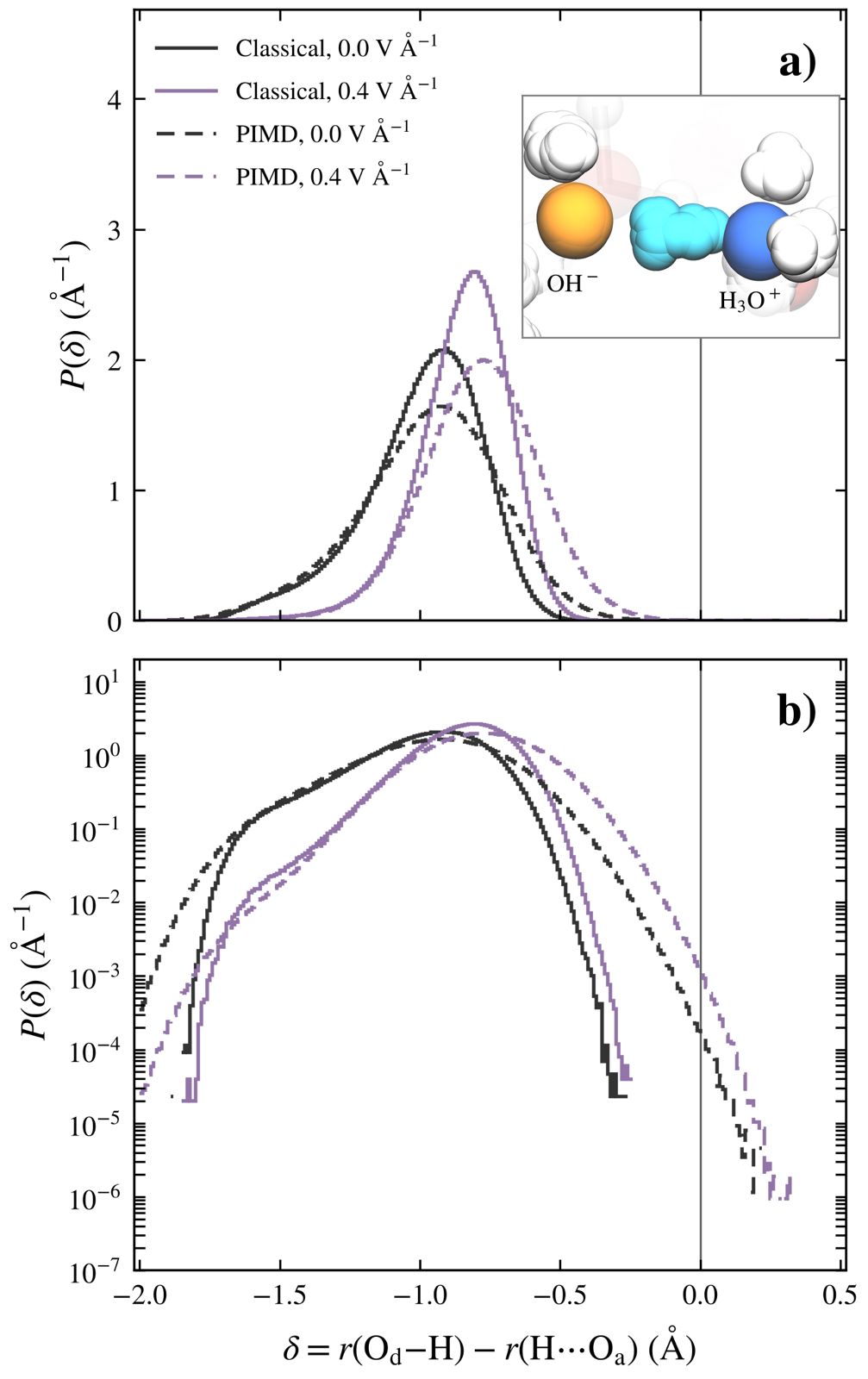}
    \caption{\small Proton-sharing probability density \(P(\delta)\) in MB-pol water at zero field (black) and at \(0.4\,\mathrm{V\,\mathring{A}^{-1}}\) (purple).
    Solid curves show simulations with classical nuclei, and dashed curves show PIMD with 32 beads. 
    The same distributions are shown with (a) a linear and (b) a logarithmic vertical axis. The inset of (a) shows an instantaneous configuration resembling a hydronium-hydroxide ion pair sampled in the 32-bead PIMD simulation at $0.4~\vA$.}
    \label{fig:psc}
\end{figure}
These observations, together with the comparison in Table~\ref{tab:thresholds}, provide context for the broad agreement in trends of field-induced destabilization despite quantitative differences. 
They do not quantify DFT errors in bulk dissociation onsets at lower fields or establish cancellation between DFT errors and neglected NQEs. 
Within this scope, MB-pol provides a complementary description of neutral-water stability based on a many-body potential trained on CCSD(T) reference data.

The $0.4$--$0.5~\vA$ interval in which the MB-pol trajectories with quantum nuclei lose stability includes the $0.44~\vA$ ionization/desorption onset reported for crystalline ice on Pt at 109~K \cite{Rothfuss2003} (Table~I).
These comparable field scales suggest that the MB-pol instability occurs in a physically relevant strong-field regime.
However, the experiments involve metal-supported films, nonuniform fields, and coupled ionization and desorption, so this comparison does not establish a homogeneous bulk-liquid dissociation threshold.

The MB-pol results thus distinguish field-induced ordering within the neutral molecular regime from the loss of stable propagation at stronger fields. 
NQEs leave the qualitative ordering sequence largely unchanged over the range examined, while substantially lowering the field at which MB-pol trajectories become unstable. 
The enhanced probability of nearly symmetric proton-sharing configurations is consistent with an approach to a reactive regime. 
Whether these geometries are associated with trajectory failure remains to be established, and determining whether they lead to ionic products requires a reactive description. 
Future work will focus on extending MB-pol to include water autoionization through a reactive many-body formalism based on CCSD(T) reference data.

\section{Conclusions}

We have used a newly developed finite-field implementation of MB-pol to investigate the response of bulk water to static and homogeneous electric fields, treating the nuclei through classical MD, PIMD, and RPMD simulations. 
The coupled-cluster-informed many-body representation offered by MB-pol provides a complementary perspective to previous simulations based on empirical force fields or density functionals, while explicitly accounting for molecular flexibility and many-body polarization within the neutral-water manifold.

The simulations reveal a sequence of structural and dynamical changes as the electric field strength increases. 
Increasing the field initially aligns the molecular dipoles and enhances their magnitudes, while reorganizing the HB network toward fourfold-coordinated, two-donor/two-acceptor environments and six-membered rings. 
These structural changes are accompanied by a marked suppression of molecular reorientation, HB-partner exchange, and translational diffusion. 
Near $0.3~\vA$, orientational polarization approaches saturation, tetrahedral coordination and six-membered rings dominate, and no sustained translational diffusion is resolved over the analyzed time interval.
Thus, the observed arrest cannot be attributed solely to dipolar alignment: it involves the simultaneous development of persistent HB connectivity, tetrahedral coordination, and intermediate-range oxygen order. 
Classical- and quantum-nuclei simulations display the same qualitative ordering sequence, although NQEs affect the extent of crystalline ordering at a given field and substantially shorten the continuous HB correlation times.

The combined crystallinity analysis further shows that dynamical arrest does not uniquely determine the microscopic structure of the arrested state. 
In the PIMD MB-pol trajectory at $0.4~\vA$, $65.1\%$ of the molecules are classified as having bulk ice-Ih/Ic environments and a single connected bulk-ice cluster contains $64.9\%$ of the entire system. 
An additional $23.2\%$ of the molecules occupy interfacial ice-like environments, while six-membered rings represent $93.4\%$ of the HB-ring population. 
Although the finite-cell oxygen structure factor does not display sufficiently sharp features to establish long-range crystallinity independently, the agreement between local oxygen order, cluster connectivity, and HB-network topology supports partial crystallization with extensive connected ice-like order.

This microscopic organization differs substantially from the ferroelectric glassy water (f-GW) state obtained in the earlier BLYP-D3 AIMD simulations at $0.15~\vA$ \cite{CassoneMartelli2024}. 
In that system, only $9.6\%$ of the molecules are classified as bulk ice-like and the largest connected bulk cluster contains just $3.9\%$ of the water molecules. 
Moreover, the six-membered-ring population of $67.4\%$ coexists with a substantial fraction of five-membered rings, revealing persistent topological disorder. 
The AIMD state is therefore predominantly amorphous despite its local tetrahedrality, ferroelectric polarization, and arrested dynamics. 

Above $0.3~\vA$, tetrahedral and HB-ring order vary nonmonotonically in the classical MB-pol simulations.
With quantum nuclei, high tetrahedral and HB-ring order persists at $0.4~\vA$, while stable propagation is lost between $0.4$ and $0.5~\vA$.
With classical nuclei, loss of stable propagation occurs only near $0.9~\vA$.
Nuclear delocalization preserves the qualitative ordering sequence while substantially broadening the proton-sharing distributions.
At $0.4~\vA$, the fraction of PIMD configurations with ion-pair-like coordination is nearly an order of magnitude larger than its zero-field value.
This enhancement shows that the field favors incipient proton-transfer geometries within MB-pol's description of neutral molecular water.

The loss of stability marks the observed propagation limit of MB-pol's neutral-water representation under the conditions studied.
Nevertheless, the quantum-nuclear interval of $0.4$--$0.5~\vA$ is comparable in scale to dissociation fields reported in reactive AIMD and includes the $0.44~\vA$ ionization/desorption onset measured for crystalline ice on Pt at 109~K. 
This numerical proximity is suggestive but does not imply equivalence between homogeneous bulk instability and interfacial, metal-assisted ionization and desorption.

Overall, the present results establish a coupled sequence of polarization, HB-network ordering, partial crystallization, dynamical arrest, and quantum-enhanced destabilization in finite-field MB-pol water. 
They also emphasize that electrofreezing encompasses more than one possible arrested structure and that structural classification cannot be inferred from diffusion, polarization, or rotationally averaged pair correlations alone. 
Future developments of reactive, coupled-cluster-based water potentials will be required to connect the accurate neutral many-body landscape described by MB-pol continuously to field-induced proton transfer, ionic solvation, and charge transport. 
The central result is that a common qualitative sequence of collective ordering coexists with a pronounced quantum enhancement of proton-sharing fluctuations and a lower observed limit of stable molecular propagation.

\section{Acknowledgments}
This research was supported by the National Science Foundation through grant no.~2311260.
Computational resources were provided by the Advanced Cyberinfrastructure Coordination Ecosystem: Services \& Support (ACCESS) program, which is supported by National Science Foundation grants nos. 2138259, 2138286, 2138307, 2137603, and 2138296. 
G.~C. thanks CINECA for high-performance computing resources and support provided through the ISCRA initiative. 
G.~C. acknowledges financial support by the Project ``Space It Up'' funded by ASI and MUR (contract no. 2024-5-E.0, CUP no. I53D24000060005).

\section{Data Availability}
The finite-field implementation in MBX v1.4.9 is available at \url{https://github.com/paesanilab/MBX/tree/alpha}.
The simulation input files are available at \url{https://github.com/paesanilab/Data_Repository/tree/main/electrofreezing} 
and the trajectories are available upon reasonable request.

\bibliography{JCP/references_new.bib}

\end{document}